\documentclass[9pt,journal]{IEEEtran}
\usepackage[T1]{fontenc}
\usepackage{mathptmx}
\usepackage{graphicx,cite,url,amsmath,amssymb,balance}
\graphicspath{{figures/}}
\newcommand{\iet}{\mbox{iE\textsuperscript{2}Twin}}
\title{\fontsize{24pt}{28pt}\selectfont
	Intelligent Electromagnetic Environment Twin for 6G:
	Autonomous Generation, Control, and Evolution}
\author{Xinwen Chen, Ruisi He, Zhengyu Zhang,
Wanyuan Guan, and Yajing Li
\thanks{\emph{The authors are with Beijing Jiaotong University.}}}

\begin{document}
\maketitle

\begin{abstract}
	The electromagnetic environment plays a critical role in radio propagation, yet accurately characterizing, controlling, and reproducing it remains challenging. The development of sixth-generation (6G) wireless systems further requires large-scale simulations across diverse, dynamic, and difficult-to-access environments. This article proposes an Intelligent Electromagnetic Environment Twin (\iet) as a digital foundation for wireless simulation. The proposed framework integrates two complementary approaches: generative construction of diverse and controllable electromagnetic environments independent of existing geographical sites, and reconstruction of real-world environments from satellite imagery and other observations. Both approaches support autonomous dynamic evolution by maintaining consistency among physical objects, electromagnetic properties, and radio nodes over time. Representative examples illustrate the capabilities of generative construction, reality-driven reconstruction, and dynamic evolution. A web-based platform is developed to integrate these capabilities into a common simulation workflow. By making electromagnetic environments available on demand, \iet\ enables controlled radio propagation studies and supports large-scale training data generation, cross-scenario model validation, and wireless system development, even for scenarios where field measurements are impractical.
\end{abstract}

\section{Introduction}
\IEEEPARstart{W}{ireless} propagation is fundamentally governed by the surrounding electromagnetic environment. The development of sixth-generation (6G) wireless systems requires large-scale simulations and performance evaluation across diverse propagation environments~\cite{he2025cost}. However, acquiring a large number of such environments through field measurements or manual modeling is costly and time-consuming. This challenge is particularly pronounced in remote and mountainous regions, where field measurements may be difficult or even infeasible. Meanwhile, in practical channel measurements, buildings, vegetation, terrain, and moving objects jointly affect channel characteristics, making it difficult to isolate individual environmental effects and explain the observed channel variations. Furthermore, existing physical environments are difficult to modify and reproduce under controlled conditions. These challenges call for a common simulation foundation capable of providing diverse, controllable, and dynamically evolving electromagnetic environments on demand, thereby supporting propagation mechanism investigations, large-scale model training, and wireless system validation beyond the limitations of physical environments.

Digital twin channels (DTCs) establish a correspondence between physical radio channels and their digital representations to support channel prediction and network operations~\cite{wang2025dtc}. Channel knowledge maps further exploit location-dependent channel information for environment-aware communications~\cite{zeng2024ckm}. More recently, generative DTCs have introduced generative artificial intelligence (AI) into environment reconstruction and channel generation for AI-native networks~\cite{liu2025gdtc}. Recent advances in AI-based channel prediction further emphasize the importance of environmental information and physical propagation knowledge for site-specific channel modeling~\cite{he2026channel}. However, a fundamental challenge remains: how can diverse and controllable electromagnetic environments be made available on demand for wireless research?

Advances in generative AI and computer vision offer a promising starting point. Sat2Scene generates three-dimensional (3-D) urban scenes from satellite imagery~\cite{li2024sat2scene}, and compositional models such as CityDreamer4D support the synthesis of dynamic urban worlds~\cite{xie2026city}. While these models primarily address visual appearance, geometry, or motion, wireless experimentation places additional requirements on the generated world. Its objects must have radio-frequency material properties, its geometry must support propagation computation, and its motion must remain synchronized with the states of communication nodes. A visually convincing scene alone is insufficient.

To address these challenges, we propose an Intelligent Electromagnetic Environment Twin (\iet). Its first contribution is to create new worlds without requiring an existing geographical site as input. A description of the desired environment, together with spatial constraints and random seeds, specifies an ensemble of plausible scenes rather than a single layout. Its second contribution is to construct electromagnetic twins of existing sites from satellite imagery and complementary observations. This route aims to preserve the geographical structure of the observed world. In both cases, the twin supports controlled modifications and autonomous temporal evolution within a common physical--electromagnetic representation.

The proposed \iet\ is intended to serve as a common simulation foundation for wireless communication research. By controlling individual environmental variables while keeping other conditions unchanged, researchers can investigate the physical mechanisms underlying channel variations. By generating diverse environmental realizations, they can conduct large-scale simulations, produce training datasets, and evaluate the generalization of wireless models. By reconstructing existing sites, they can extend preliminary communication studies to geographical regions that are difficult to access. The combination of these capabilities makes electromagnetic environments an on-demand, controllable, and reusable experimental resource for future wireless research.

\begin{figure*}[t]
\centering
\includegraphics[width=0.98\textwidth]{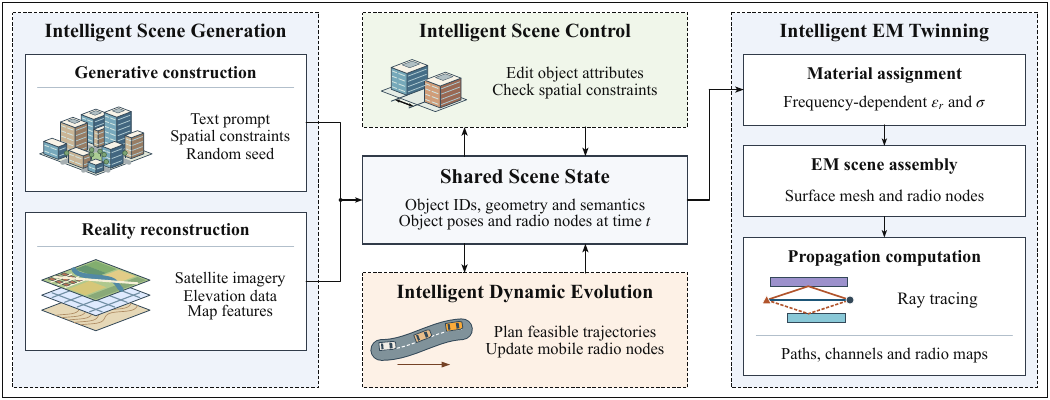}
\caption{Functional framework of \iet.}
\label{fig:framework}
\end{figure*}

\begin{figure*}[t]
\centering
\includegraphics[width=0.98\textwidth]{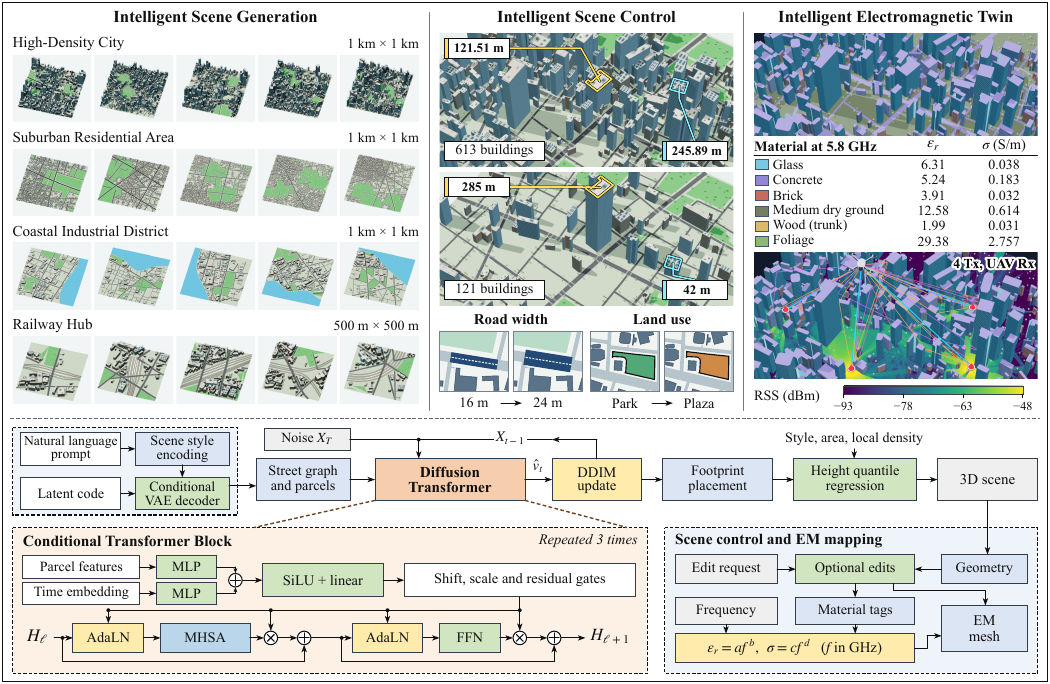}
\caption{Demonstration of generative electromagnetic environment construction.}
\label{fig:generative}
\end{figure*}

\begin{figure*}[t]
\centering
\includegraphics[width=0.98\textwidth]{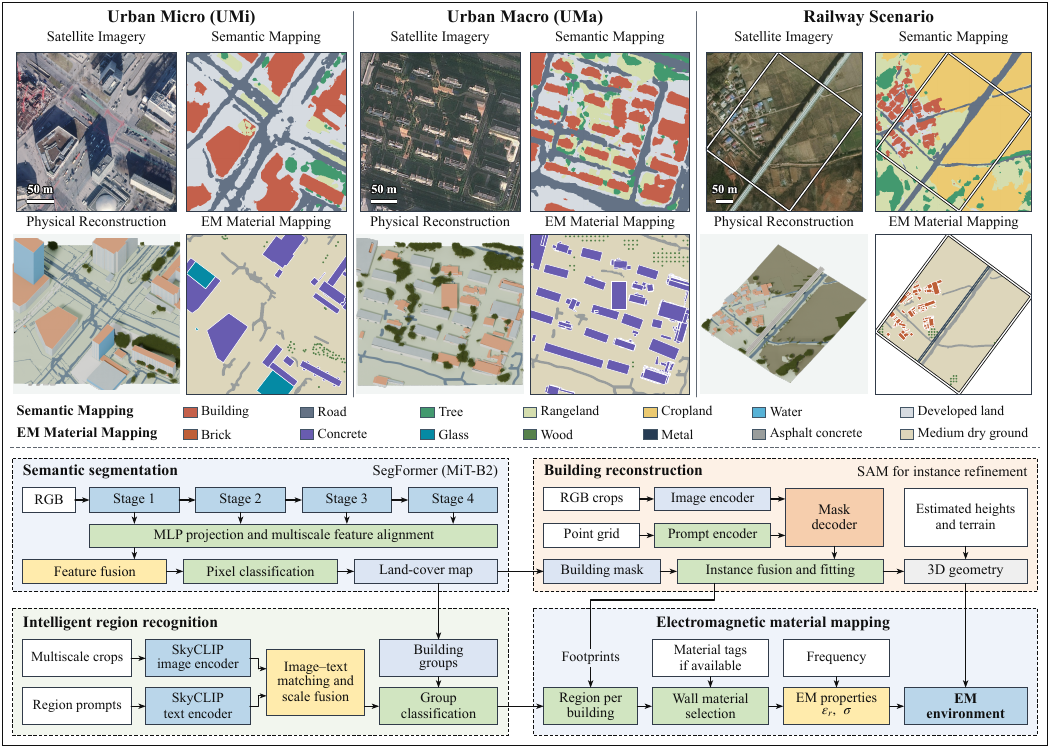}
\caption{Demonstration of reality-driven electromagnetic environment reconstruction.}
\label{fig:reconstruction}
\end{figure*}

\begin{figure*}[t]
\centering
\includegraphics[width=0.98\textwidth]{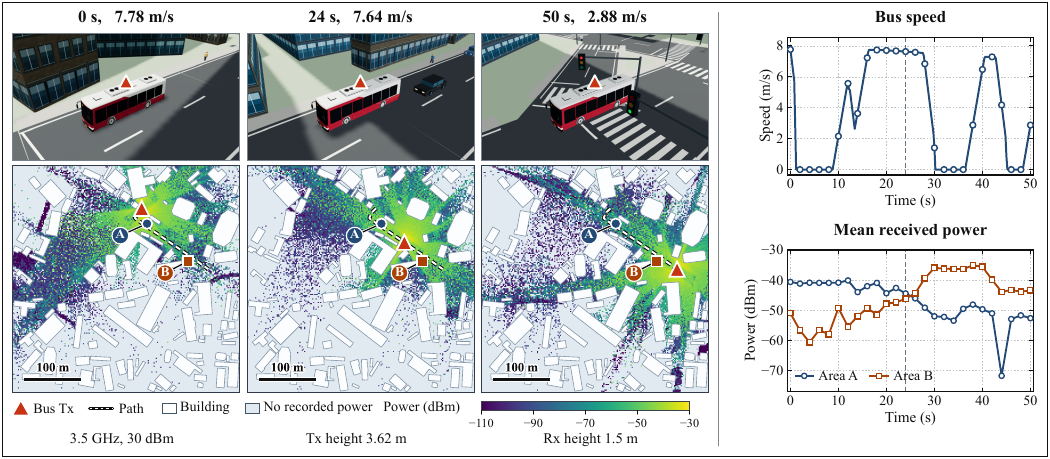}
\caption{Demonstration of dynamic electromagnetic environment evolution.}
\label{fig:evolution}
\end{figure*}

\section{Intelligent Electromagnetic Environment Twin Framework}
The framework in Fig.~\ref{fig:framework} consists of four functional modules: intelligent scene generation, scene control, dynamic evolution, and electromagnetic (EM) twinning. Scene generation includes both generative construction and reality-driven reconstruction. Both approaches produce a shared scene representation that records object geometry, semantics, electromagnetic properties, and motion states. The other three functions operate on this representation, allowing researchers to construct, modify, and reproduce electromagnetic environments under controlled conditions.

\subsection{Intelligent Scene Generation}
Two modes of scene generation address different research needs. When a specific physical site is not required, an environment is constructed from a description of its functional type, area, road structure, building density, and other spatial attributes. A language-based parser converts these requirements into structured conditions. Conditional generative models then sample road layouts and building configurations. The sampled geometry is assembled into explicit 3-D objects subject to spatial constraints. Independent seeds introduce diversity while the conditions preserve the intended scene characteristics. Randomness should produce different credible environments, not arbitrary combinations of objects.

When a specific site is required, the input is instead a set of observations. Satellite images provide large-area information about the distribution of buildings, roads, vegetation, and water. Semantic segmentation and instance extraction recover different classes of objects and their boundaries. Elevation models and map data, when available, supplement information that cannot be reliably determined from overhead imagery alone. Fine-scale observations, such as street-level images or point clouds, can complement these inputs when greater geometric detail is required. The resulting objects use the same representation as those constructed by the generative route. This allows both synthetic and reconstructed scenes to be used by the same downstream processing modules.

\subsection{Intelligent Scene Control}
Scene control enables the construction of related environments without requiring an entirely new scene. A request such as increasing road width, reducing building density, or modifying the height of a particular building is translated into a structured object-level operation. The edited geometry must comply with spatial relationships, including road connectivity, building placement, and non-overlap constraints. Corresponding electromagnetic material assignments are retained or updated according to the changed object semantics.

The importance of scene control lies in its ability to separate environmental factors that are coupled in practical channel measurements. For example, researchers can independently modify building height, vegetation distribution, road width, or material properties while preserving the remaining environmental conditions and radio configurations. Changes in propagation paths, received power, and multipath characteristics can then be examined under these controlled conditions. Unlike physical environments, which are difficult to modify and reproduce, the twin supports repeatable comparative experiments. 

\subsection{Intelligent Dynamic Evolution}
Real environments change over time. Vehicles and pedestrians move, traffic signals regulate motion, and communication devices may be carried by moving objects. The twin therefore maintains the identities and poses of scene objects across successive states instead of generating each frame independently. Road topology, motion conditions, and surrounding object states serve as inputs to a motion model. A constrained trajectory planner ensures that agents follow feasible routes and respect relevant traffic and occupancy constraints.

The location and orientation of a mobile transmitter or receiver are derived from the pose of its host object. At each propagation sampling instant, the model updates the corresponding environmental geometry and radio-node states together. This enables studies of intermittent blockage, moving scatterers, and time-varying coverage. The resolution of the motion model and that of propagation computation need not be identical; propagation can be evaluated at selected scene states according to the required temporal resolution and available computing resources.

\subsection{Intelligent Electromagnetic Twinning}
Electromagnetic twinning converts a physical world into a radio-computable one. Scene semantics, regional context, and available material information are used to infer material classes. These classes determine frequency-dependent properties, such as relative permittivity and conductivity, initialized using standardized material models~\cite{itu2025p2040}. Object classes and material classes are not interchangeable. Buildings that serve similar functions may have different wall materials, and different surfaces of one building may exhibit different electromagnetic responses.

The electromagnetic representation combines the scene geometry and material assignments with configured radio nodes, antenna parameters, and carrier frequencies. A propagation solver, such as ray tracing (RT)~\cite{hoydis2023sionna}, computes radio interactions supported by the adopted model, including reflection, diffraction, and transmission where enabled. Depending on the research task, the output may consist of propagation paths, link-level channel responses, or spatial received-power maps. The distinction between model-derived electromagnetic states and measured radio quantities is particularly important when reconstructed sites are used for quantitative validation.

\section{Electromagnetic Environment Construction and Evolution}
The proposed \iet\ provides three complementary capabilities for wireless research: creating electromagnetic worlds that do not necessarily exist in reality, reconstructing those that already exist, and enabling these worlds to evolve autonomously over time. The following examples demonstrate how these capabilities provide diverse, geographically grounded, and time-varying electromagnetic environments for wireless experimentation.

\subsection{Generative Electromagnetic Environment Construction}
A distinctive capability of \iet\ is the ability to create diverse electromagnetic environments without relying on the geometry of an existing geographical site. As illustrated in Fig.~\ref{fig:generative}, four representative scene types are generated from natural-language prompts: a high-density city, a suburban residential area, a coastal industrial district, and a railway hub. Five independent realizations are generated for each prompt, yielding 20 different environments. While preserving the characteristics specified by each prompt, these realizations exhibit variations in road layouts, building distributions, and spatial structures. The underlying generation workflow combines conditional variational autoencoders (VAEs) with diffusion transformers ~\cite{peebles2023dit} and denoising diffusion implicit model (DDIM) sampling~\cite{song2021ddim}, as illustrated in the lower panels of Fig.~\ref{fig:generative}.

Beyond random generation, \iet\ allows researchers to prescribe and modify specific environmental characteristics. In the high-density urban example, the heights of two selected buildings are adjusted from 121.51 to 285~m and from 245.89 to 42~m, respectively, while the number of buildings is reduced from 613 to 121. Other examples include widening a road from 16 to 24~m and converting a park into a plaza. Such flexibility allows researchers to construct related environments with controlled differences rather than relying solely on independent random samples.

The generated physical worlds are further transformed into computable electromagnetic environments through frequency-dependent material assignment and radio propagation modeling. An example at 5.8~GHz is presented in Fig.~\ref{fig:generative}, including electromagnetic material distributions, propagation paths between four transmitters and an unmanned aerial vehicle (UAV) receiver, and a received signal strength (RSS) map.

The value of generative construction lies in its ability to supply electromagnetic environments at the scale required by wireless research. For instance, a researcher evaluating an urban channel model can request a large ensemble of districts with specified scene characteristics and independently sampled layouts. Each realization provides an explicit physical environment, electromagnetic material representation, and associated propagation data once the radio configuration is specified. Such ensembles can support statistical channel analysis, large-scale training data generation, and cross-environment evaluation of wireless models. The environment is therefore no longer limited to a small collection of predefined simulation scenarios.

\subsection{Reality-Driven Electromagnetic Environment Reconstruction}
While generative construction expands the range of environments available for wireless research, many communication tasks require an electromagnetic representation of a specific geographical site. To address this requirement, \iet\ reconstructs electromagnetic environments directly from satellite imagery and complementary geographical information.

Three representative reconstruction examples are presented in Fig.~\ref{fig:reconstruction}, covering UMi-type urban environments, UMa-type urban environments, and railway scenarios. Despite their substantially different spatial structures and land-cover distributions, all three environments are reconstructed using a common framework. Each example illustrates the transformation from satellite imagery to semantic mapping, three-dimensional physical reconstruction, and electromagnetic material mapping.

The corresponding technical workflow is summarized in the lower panels of Fig.~\ref{fig:reconstruction}. Semantic segmentation and building instance extraction are supported by SegFormer~\cite{xie2021segformer} and SAM~2~\cite{ravi2025sam2}, while remote-sensing vision--language modeling~\cite{wang2024skyscript} provides regional semantic priors for electromagnetic material assignment. The resulting electromagnetic representations distinguish materials such as brick, concrete, glass, asphalt concrete, and medium dry ground. Material assignments derived from remote-sensing information and regional priors represent initial estimates rather than directly measured electromagnetic properties.

This capability complements generative construction by providing site-specific electromagnetic environments. Researchers can investigate wireless propagation in specific cities, railway corridors, or industrial areas without manually constructing their complete digital models. Reconstructed environments can also serve as independent evaluation scenarios for models trained on generated worlds, providing a basis for investigating their transferability to real geographical conditions.

\subsection{Autonomous Dynamic Evolution}
Both generated and reconstructed electromagnetic worlds can be extended from static environments to dynamically evolving ones. This capability allows wireless experiments to account for the temporal variations of environmental objects, communication nodes, and propagation conditions within a unified representation.

An urban traffic example with a bus-mounted transmitter is presented in Fig.~\ref{fig:evolution}. The carrier frequency and transmit power are set to 3.5~GHz and 30~dBm, respectively. The transmitter is positioned at a height of 3.62~m, while the radio maps are computed at a receiver height of 1.5~m. During the 50-s evolution, vehicles move according to the road structure, traffic signals, and surrounding traffic conditions. The physical environment and mobile radio nodes are synchronously updated, yielding a sequence of 26 electromagnetic environment states with corresponding simulated radio maps at 2-s intervals.

Representative physical scenes and their corresponding radio maps at 0, 24, and 50~s are illustrated on the left side of Fig.~\ref{fig:evolution}. The bus speeds at these instants are 7.78, 7.64, and 2.88~m/s, respectively. As shown in the upper-right panel of Fig.~\ref{fig:evolution}, the vehicle exhibits successive periods of acceleration, deceleration, and stopping rather than moving at a constant speed. The mean received power in two fixed geographical areas is further presented in the lower-right panel of Fig.~\ref{fig:evolution}. Area A receives relatively stronger signals during the earlier part of the evolution, while Area B becomes stronger as the bus moves along its trajectory. These results illustrate the temporal redistribution of radio coverage associated with changes in the physical environment and transmitter location.

Autonomous dynamic evolution therefore extends electromagnetic environments from individual spatial realizations to time-indexed sequences. Such sequences provide a basis for investigating non-stationary channels, dynamic blockage, mobility-dependent coverage, and the temporal generalization of learning-based wireless models. By combining spatial diversity with temporal variability, \iet\ supports the construction of electromagnetic environment resources for a broader range of wireless research tasks.

\section{Online Realization: The \iet\ Platform}

\begin{figure}[!t]
	\centering
	\includegraphics[width=\columnwidth]{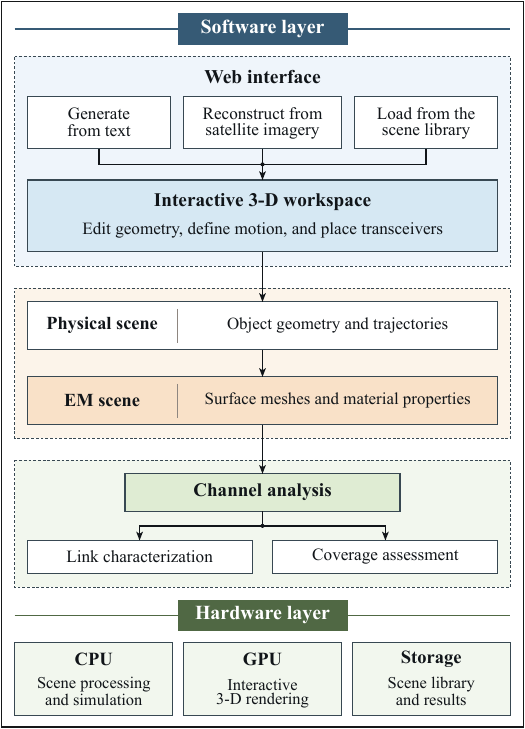}
	\caption{Architecture of the proposed \iet\ online platform.}
	\label{fig:plat}
\end{figure}

To make electromagnetic environments available as a reusable simulation resource, we have developed the web-based \iet\ platform~\cite{ieetwinplatform}. The platform is designed to provide the environmental foundation required by different wireless research tasks, rather than to implement a particular communication model or algorithm. As illustrated in Fig.~\ref{fig:plat}, scene generation, reality-driven reconstruction, environmental control, dynamic evolution, and radio propagation computation are integrated within a common 3-D research workspace.

A text prompt can generate several districts that meet the same 
design constraints but differ in street layout and building 
placement. For a study tied to a particular site, the platform 
reconstructs the scene from satellite imagery. Researchers can 
also reopen a scene from the library to compare deployments in 
the same environment.

Within the workspace, researchers can change building heights 
and density, adjust road widths, and specify the positions or 
trajectories of transmitters and receivers. These controls allow 
two complementary experiments at a street corner. With both 
radios fixed, varying the height of a corner building isolates 
the effect of that change on the link. With the buildings held 
fixed, moving a transmitter along a bus route reveals how the 
channel evolves as the bus approaches and passes the corner.

The platform maintains two representations of the same 
environment. The physical scene records object geometry and 
motion. At a selected time, the platform uses the object 
positions to construct surface meshes and assigns electromagnetic 
(EM) properties to the surfaces according to their materials and 
the carrier frequency. A change in geometry or motion thus 
carries through to the EM scene used for channel analysis.

Researchers can examine the same experiment at two spatial 
scales. Link characterization tracks how received power and 
multipath delays vary along a route. Coverage assessment shows 
where a change in transmitter placement improves reception and 
where gaps remain. Together, these views help distinguish a 
local change along the route from a shift in coverage across 
the district.

The hardware layer provides computing and storage resources for scene processing, model execution, interactive 3-D rendering, and propagation simulation. The scene library and simulation results are stored for subsequent analysis and repeated experiments. Researchers can modify individual experimental conditions and compare the results with a common baseline.

The platform provides a common simulation foundation for wireless communication research, independent of specific channel models or communication algorithms. Researchers can configure transmitters, receivers, and other simulation parameters within the same electromagnetic environment. Large sets of generated scenes support model training, performance evaluation, and cross-environment generalization studies. Reconstructed scenes enable site-specific simulations, including those in regions where field measurements are difficult to conduct. Scene editing and dynamic evolution allow researchers to isolate environmental effects and investigate time-varying propagation conditions. These capabilities make the platform applicable to a wide range of wireless research tasks, from channel modeling to communication system design and validation.

\section{Open Issues}
\subsection{High-Fidelity Environment Generation and Reconstruction}
The geometry required for a credible urban layout differs from that needed for accurate radio propagation. Approximate building footprints may be adequate for studying large-scale blockage, whereas facade structures, windows, roof boundaries, and roadside objects can affect local multipath. Current satellite-driven reconstruction has limited access to facade details and occluded objects. Generative models must also learn realistic spatial relationships and distributions at finer scales, including uncommon but important configurations, without losing controllability over the overall scene.

A promising direction is hierarchical scene construction. Regional morphology and road topology define the coarse scene, with object-level and surface-level geometry progressively introduced according to available observations and propagation requirements. Remote-sensing imagery can be combined with oblique images, LiDAR, and existing map descriptions for reconstruction. For generative scenes, geometric constraints and learned morphological priors should jointly regulate the generation of fine details. Evaluation should distinguish visual quality from geometric accuracy and examine footprint overlap, height errors, topology violations, and the effects of geometric errors on predicted channels.

\subsection{Electromagnetic Accuracy and Granularity}
Assigning a material class to an entire building offers a practical first approximation but ignores differences between glass windows, concrete walls, metal structures, and other facade components. Even surfaces within the same material class may differ in permittivity, conductivity, thickness, or roughness. More precise electromagnetic twinning requires a representation that can vary from object-level material labels to surface-level parameters and, where justified by observations, spatially varying properties.

Vision--language models and material priors can provide initial estimates at different granularities. Multi-frequency and multi-location channel measurements can then refine relevant parameters through differentiable RT or other physically constrained estimation methods. A central difficulty is that errors in geometry and material properties may lead to similar changes in the predicted channel. Fine-grained material calibration must address this ambiguity rather than simply increasing the number of adjustable parameters. Appropriate benchmarks should evaluate both agreement with independent radio measurements and uncertainty in the inferred parameter fields.

\subsection{Computational Efficiency and Scalability}
Large-scale scene generation, detailed geometric rendering, and repeated propagation computation impose different demands on computing resources. A dynamic urban scene may contain thousands of static objects and hundreds of moving objects. Rendering or recalculating every object and every radio interaction at maximum resolution for all time instants is rarely necessary. The critical question is how to preserve the structures and propagation mechanisms relevant to a task with a limited computational budget.

A multi-resolution representation could retain fine geometry around dominant propagation paths while simplifying less influential objects. Static geometry, spatial acceleration structures, and reusable propagation information can be cached, with only affected objects or links updated when the environment evolves. Adaptive temporal sampling can allocate more computation to rapid changes such as blockage transitions. Learned radio-map surrogates may complement high-fidelity RT for coarse exploration, reserving detailed computation for selected environments. The resulting trade-off should be evaluated in terms of geometric and propagation errors, memory consumption, and end-to-end latency. Reducing visual rendering cost alone does not guarantee efficient or accurate electromagnetic computation.

\section{Conclusion}

This article has introduced \iet\ as a fundamental simulation infrastructure for wireless communication research. By combining generative construction, reality-driven reconstruction, and autonomous dynamic evolution, \iet\ makes electromagnetic environments available beyond the limited collection of existing and accessible physical scenes. Its controllable physical--electromagnetic representation enables repeatable experiments for investigating the influence of environmental factors on wireless propagation. Large populations of generated environments can support communication model training, statistical analysis, and generalization evaluation, while reconstructed environments extend preliminary simulation studies to specific geographical sites, including regions where field measurements are difficult to conduct. The associated online platform integrates these capabilities into a common research workflow. By making electromagnetic environments an on-demand, controllable, and reusable digital resource, \iet\ provides a foundation for wireless propagation research, communication model development, and the design and validation of future wireless systems.


\begin{thebibliography}{00}
	
	\bibitem{he2025cost}
	R. He \emph{et al.},
	``COST CA20120 INTERACT Framework of Artificial Intelligence-Based Channel Modeling,''
	\emph{IEEE Wireless Commun.}, vol. 32, no. 4, Aug. 2025,
	pp. 200--207, doi: 10.1109/MWC.010.2400253.
	
	\bibitem{wang2025dtc}
	H. Wang \emph{et al.},
	``Digital Twin Channel for 6G: Concepts, Architectures and Potential Applications,''
	\emph{IEEE Commun. Mag.}, vol. 63, no. 3, Mar. 2025,
	pp. 24--30, doi: 10.1109/MCOM.001.2400213.
	
	\bibitem{zeng2024ckm}
	Y. Zeng \emph{et al.},
	``A Tutorial on Environment-Aware Communications via Channel Knowledge Map for 6G,''
	\emph{IEEE Commun. Surveys Tuts.}, vol. 26, no. 3,
	3rd Quart. 2024, pp. 1478--1519,
	doi: 10.1109/COMST.2024.3364508.
	
	\bibitem{liu2025gdtc}
	Z. Liu \emph{et al.},
	``Generative Digital Twin Channel: Bridging Fully-Decoupled RAN and AI-Native Solutions,''
	\emph{IEEE Commun. Mag.}, vol. 63, no. 10, Oct. 2025,
	pp. 20--26, doi: 10.1109/MCOM.001.2400753.
	
	\bibitem{he2026channel}
	R. He \emph{et al.},
	``Artificial Intelligence Empowered Channel Prediction: A New Paradigm for Propagation Channel Modeling,''
	arXiv:2601.09205, Jan. 2026.
	[Online]. Available: \url{https://arxiv.org/abs/2601.09205}.
	Accessed on: Dec. 21, 2026.
	
	\bibitem{li2024sat2scene}
	Z. Li \emph{et al.},
	``Sat2Scene: 3D Urban Scene Generation from Satellite Images with Diffusion,''
	\emph{Proc. IEEE/CVF Conf. Comput. Vis. Pattern Recognit. (CVPR)},
	2024, pp. 7141--7150,
	doi: 10.1109/CVPR52733.2024.00682.
	
	\bibitem{xie2026city}
	H. Xie \emph{et al.},
	``Compositional Generative Model of Unbounded 4D Cities,''
	\emph{IEEE Trans. Pattern Anal. Mach. Intell.},
	vol. 48, no. 1, Jan. 2026, pp. 312--328,
	doi: 10.1109/TPAMI.2025.3603078.
	
	\bibitem{itu2025p2040}
	ITU-R Rec. P.2040-4,
	``Effects of Building Materials and Structures on Radio-Wave Propagation in the Range of 1 MHz to 450 GHz,''
	Sept. 2025.
	
	\bibitem{hoydis2023sionna}
	J. Hoydis \emph{et al.},
	``Sionna RT: Differentiable Ray Tracing for Radio Propagation Modeling,''
	\emph{Proc. IEEE Global Commun. Conf. Workshops (GC Wkshps)},
	2023, pp. 317--321,
	doi: 10.1109/GCWKSHPS58843.2023.10465179.
	
	\bibitem{peebles2023dit}
	W. Peebles and S. Xie,
	``Scalable Diffusion Models with Transformers,''
	\emph{Proc. IEEE/CVF Int. Conf. Comput. Vis. (ICCV)},
	2023, pp. 4172--4182,
	doi: 10.1109/ICCV51070.2023.00387.
	
	\bibitem{song2021ddim}
	J. Song, C. Meng, and S. Ermon,
	``Denoising Diffusion Implicit Models,''
	\emph{Proc. Int. Conf. Learn. Represent. (ICLR)}, 2021.
	
	\bibitem{xie2021segformer}
	E. Xie \emph{et al.},
	``SegFormer: Simple and Efficient Design for Semantic Segmentation with Transformers,''
	\emph{Adv. Neural Inf. Process. Syst.},
	vol. 34, 2021, pp. 12077--12090.
	
	\bibitem{ravi2025sam2}
	N. Ravi \emph{et al.},
	``SAM 2: Segment Anything in Images and Videos,''
	\emph{Proc. Int. Conf. Learn. Represent. (ICLR)}, 2025.
	
	\bibitem{wang2024skyscript}
	Z. Wang \emph{et al.},
	``SkyScript: A Large and Semantically Diverse Vision-Language Dataset for Remote Sensing,''
	\emph{Proc. AAAI Conf. Artif. Intell.},
	vol. 38, no. 6, 2024, pp. 5805--5813,
	doi: 10.1609/aaai.v38i6.28393.
	
	\bibitem{ieetwinplatform}
	Beijing Jiaotong University,
	``iE$^2$Twin: Intelligent Electromagnetic Environment Twin.''
	[Online]. Available: \url{http://ieetwin.bjtu.edu.cn/}.
	Accessed on: Nov. 19, 2026.
	
\end{thebibliography}
\end{document}